# Intelligent Feedback for Individualized Introductory Programming Exercises

Francisco de Assis Zampirolli | Fernando Teubl | Paulo Henrique Pisani | Thiago Alexandre Paiares e Silva

Center for Mathematics, Computation and Cognition, Federal University of ABC (UFABC), São Paulo, Brazil

**Correspondence:** Francisco de Assis Zampirolli (fzampirolli@ufabc.edu.br)

## ABSTRACT

This paper proposes a method to improve programming instruction in an interdisciplinary Bachelor of Science and Technology program by integrating Artificial Intelligence (AI) into the code assessment process. Programming skills are a fundamental part of Engineering and Computer Science degrees. Using the Virtual Programming Lab plugin for Moodle, students complete parameterized exercises that generate unique problem instances and test cases for each individual. An embedded AI system, powered by a selection of seven widely used Large Language Models, analyzes students' code and provides automated feedback upon each correction request. This AI-based approach promotes scalable assessment while supporting student autonomy. Preliminary results indicate significantly positive student perceptions across key pedagogical dimensions, including idea generation, clarity of explanations, learning autonomy, and feedback timeliness.

## 1 | Introduction

Learning to program is a key skill for Engineering and Computer Science degrees. With the widespread use of generative Artificial Intelligence (AI), in particular, large language models (LLMs), several concerns have been raised regarding their impact on education. For instance, students' over-reliance on models to obtain answers can reduce their problem-solving skills. Although these risks must be considered, this new technology can also provide new opportunities for students [1].

Typically, introductory programming courses involve many students, which represents several challenges. One of these challenges is how to provide feedback and grade activities within a suitable time window. In this context, automated assessment tools can be employed. A recent systematic review of these tools reported that automatic feedback is often limited to indicating whether tests have passed/failed, showing obtained versus expected outputs, and showing how the provided solution differs from a reference code [2].

Recently, AI has been applied to automated feedback of programming exercises [3, 4]. This paper focuses on the use of LLMs, which have been a key component in numerous applications [5]. LLMs have demonstrated powerful capabilities to understand and generate both natural language and source code [6]. These capabilities can improve automated assessment tools, providing more informative feedback to students. In fact, regarding automated assessment of programming exercises, LLMs have been used for tasks such as supporting grading, providing feedback, and hints to students.

This paper investigates a proposal to enhance automatic feedback by applying LLMs to provide hints to the students. Firstly, a standard non-AI grader is applied using VPL. Afterwards, based on the output of the grader, our proposal provides feedback when there is a compilation error or when the obtained grade is low. Even if the obtained grade is high, the LLMs are used to provide additional feedback to the student, which can further contribute to learning. The proposed method was implemented using the Virtual Programming Lab (VPL) plugin for

**Abbreviations:** AI, Artificial Intelligence; LLM, large language model; MOOC, Massive Open Online Course; VPL, Virtual Programming Lab.

Moodle along with a set of LLMs. Moreover, the method employs parameterized and individualized questions generated by the open-source system **MCTest** [7].

The following sections are organized as follows: Section 2 introduces related work; Section 3 describes the proposed method using parameterized exercises and AI-based feedback; Section 4 presents and discusses the results; and Section 5 concludes with key findings and future work.

## 2 | Related Work

LLMs have been employed in several applications [5]. Among these applications, LLMs have also been used to enhance programming exercises. Since 2022, a trend of adopting LLMs for feedback generation in programming education has been observed [8]. LLMs have been applied to support grading, provide feedback, and generate hints to students. This section discusses previous work involving the application of LLMs in the context of programming exercises.

The performance of OpenAI Codex and GPT-3.5 in identifying errors in novice programmers' code was evaluated in [9]. The authors studied the performance of LLMs to generate feedback for help requests from the students. Analyzing 150 help requests from a 2022 online Dart programming course, the study found that GPT-3.5 outperformed Codex, though both exhibited limitations. For example, they frequently reported non-existent issues (false positives). The authors concluded that LLMs hold potential as scalable support tools in programming education.

Another study, which also focused on answering questions from students, is [10]. That paper proposed CodeHelp, a tool in which students could fill out a form and request help, which an LLM would then answer. The form included some fields to perform the help request: language, code, error message, and question. A key contribution of the proposal is the use of guardrails to prevent students from revealing the source code of the solution. CodeHelp was applied in a computer and data science course with 52 students. Different from most papers we studied, the authors of CodeHelp made the source code available, which is a positive aspect. Our paper also provides the source code of the proposal, which eases its adoption by other institutions.

Later, [3] introduced CodeAid, an LLM-based programming assistant, which was also designed to prevent direct solution disclosure through guardrails. The study detailed CodeAid's semester-long deployment in a C programming course with 700 students. Research involved analyzing approximately 8000 CodeAid interactions and student feedback, conducting thematic analysis of 1749 usages for correctness and usefulness, and performing semi-structured interviews with 22 students and 8 educators. These insights led to four key design considerations for future educational AI assistants: leveraging AI benefits, optimizing query interface design, balancing response directness, and fostering trust, transparency, and control.

Apart from answering questions/requests from students, LLMs have also been applied to automate feedback. [11] assessed the utility of GPT-3.5 in automating feedback for object-oriented C# programming assignments. An experimental study involving 132 volunteer students demonstrated that the test group (66 students), who received immediate Polish-language hints, achieved a higher rate of successful consecutive submissions and rated the feedback more positively than the control group (the other 66 students). This suggests LLM-generated feedback may enhance student performance and learning outcomes.

The capacity of GPT-3.5-turbo and GPT-4 models to generate feedback for programming assignments was investigated by [12]. Their methodology included an offline evaluation of feedback correctness and accuracy of these two models. Additionally, a field experiment with the Gipy application provided GPT-generated feedback to students in a Python programming MOOC (Massive Open Online Course), with student perceptions of usability and value collected via questionnaires. Considering the potential risks and benefits of using LLMs to generate feedback, the study suggests integrating the LLM output with a reliable automated test-based feedback. Our study follows this approach by integrating LLM-based feedback with test-based feedback in Moodle VPL.

Manually grading each assignment is a labor-intensive task, which can potentially lead to delayed feedback for students [4]. Providing fast feedback can contribute to the learning process. In order to deal with this issue, the authors proposed a model named *BeGrading*, which is a fine-tuned version of *ChatQA-1.5*. The experiments involved real student data from Nile University and synthetic data generated using GPT-4 and Gemini. The reported results show that LLMs can be used for grading programming assignments.

Other recent studies that focused on grading/evaluation of programming exercises using LLMs are [13] and [14]. Karsa and Goldschmidt [13] argue that test-based evaluation can be an issue for novice programmers. It is particularly a problem for low-achieving students, who can receive a score lower than that obtained by manual evaluation. LLMs are then seen as a way to deal with this issue. The study compared the LLMs' performance to manual evaluation and concluded that LLMs can be a suitable tool to support automatic feedback, although there are some limitations that need further investigation. [14] performed an evaluation of open source LLMs and proprietary LLMs for generating feedback on programming assignments. Their study considered five open LLMs and three closed LLMs, and applied the LLMs on a dataset of student submissions of introductory Python programming exercises. The results suggest that open source LLMs are a suitable alternative to proprietary ones.

These related works collectively underscore the importance of LLMs in providing immediate support for programming education without directly revealing solutions. Table 1 shows a summary of studies focused on answering questions and providing automatic feedback using LLMs. The table presents some key characteristics of previous work, including whether the proposal is open-source, the programming language used, the LLMs employed, whether parameterized questions were considered, integration methods, and the type of application. Grading/evaluation studies were excluded from the table because they can be applied to a dataset of submissions rather than being an application, and consequently, some of the columns would not fit properly.

**TABLE 1** | A comparison between this paper and related work.

| References | Open source | Languages | LLMs | Parameterized? | Integration | Type |
| --- | --- | --- | --- | --- | --- | --- |
| [9] | No | Dart | GPT, Codex | No | DartPad[a] embedded in the ebook | Answer questions |
| [11] | No | C# | GPT | No | RunCode[b] | Automatic feedback |
| [10] | Yes | Python | GPT | No | external application/Moodle/Canvas | Answer questions |
| [12] | No | Python | GPT | No | external application | Automatic feedback |
| [3] | No | C | GPT | No | external application | Answer questions |
| **Proposal of this paper** | Yes | Python[d] | 7 LLMs | Yes | Moodle VPL[c] | Automatic feedback |

*Note:* The table shows, for each reference, whether the proposal is open source (i.e., link for the source code is available in the paper), the programming language of the exercises, LLMs used, whether it considers parameterized questions, integration, and the type of application.

[a] https://dartpad.dev/.

[b] https://runcodeapp.com/.

[c] https://moodle.org/plugins/mod_vpl.

[d] Our proposal was tested using Python, but it supports multiple programming languages, such as Java, C, C++, and JavaScript.

At the end of Table 1, we highlight our proposal. Our proposed method introduces a novel framework that supports multiple programming languages compatible with the Moodle VPL plugin, employs parameterized and individualized questions, and uniquely offers students access to seven different LLMs for comparative analysis of responses. This comprehensive and adaptable design represents a significant innovation in automated educational feedback systems. Moreover, most tools presented in previous work are external applications without direct integration with an LMS (Learning Management System), such as Moodle. CodeHelp is an exception. It can be integrated into Moodle and Canvas, but it can also be used as an external tool. Our proposal, on the other hand, is integrated with the Moodle VPL plugin. Consequently, the student does not need to copy and paste code into another form to receive feedback. The integration with the Moodle VPL plugin and the availability of source code make it easier for institutions to adopt our proposal, enhancing its potential impact.

## 3 | Methods

This section presents the process used to integrate AI into the evaluation of code submitted by students for VPL activities on Moodle. It begins with a detailed description of the architecture, followed by a brief overview of the VPL plugin and a description of the LLMs employed. Finally, it details the modifications made to the VPL execution files to support this integration.

### 3.1 | System Architecture

The diagram in Figure 1 presents the complete workflow architecture proposed in this article. The process begins when the student submits code through the Moodle/VPL environment, which triggers an automated evaluation based on auxiliary execution files that extend the native VPL structure. From this point, the workflow splits into two distinct paths: Identical and Parameterized Assessment.

In the Identical path, evaluation relies solely on the `vpl_evaluate.sh` script, as all students receive identical questions directly configured in the Moodle VPL activity. Conversely, the Parameterized path employs questions generated by **MCTest**–adapted here to support LLM-based workflows. These questions are stored in `linker.json`, while student-specific variations are listed in `students_variations.csv`, supplemented by templates available on GitHub. Additionally, students receive the Parameterized assessment either in print or as a PDF via email, both of which are generated by the system.

After the automated evaluation (in either path), the workflow reaches a decision point that determines whether further qualitative analysis is required. If an LLM is triggered, the student receives compiler feedback, the results of the test cases, and additional AI-generated diagnostic feedback. Otherwise, when no LLM invocation is needed, the student receives only compiler and test-case feedback.

All components and steps of this workflow are detailed in the subsequent subsections.

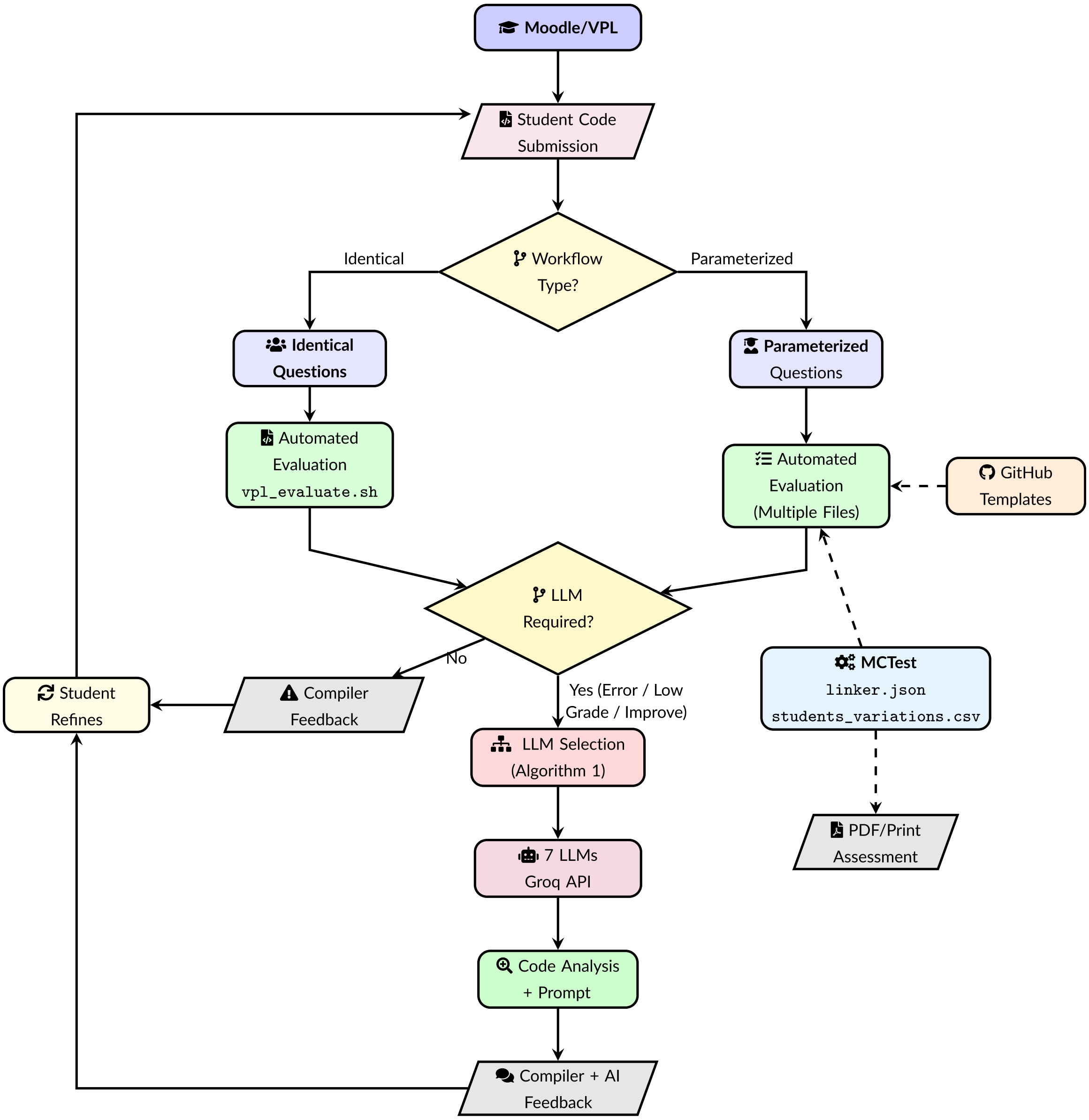

**FIGURE 1** | Architecture workflow highlighting the conditional branching for parameterized versus identical questions and LLM invocation.

## 3.2 | VPL Plugin in Moodle

The VPL plugin for Moodle is used by thousands of educational institutions worldwide (https://moodle.org/plugins/mod_vpl/stats) [15]. This tool offers several valuable features, including automated grading, score assignment, the ability to download all student submissions (not just the final one), similarity checking across submissions, and support for dozens of programming languages.

To enable advanced configurations, instructors can modify the following files in the “Execution Files” menu: `vpl_run.sh`, `vpl_debug.sh`, `vpl_evaluate.sh`, and `vpl_evaluate.cases`. The `vpl_run.sh` script defines the runtime environment for executing student code, specifying tasks such as compilation, execution, and input/output processing. The `vpl_debug.sh` script supports debugging by allowing students to view error messages and execution details. The `vpl_evaluate.sh` script is primarily responsible for automatically evaluating submissions. It defines the grading criteria and implements the logic for assigning scores, which may involve running additional tests, analyzing outputs, and integrating external tools such as AI models. The `vpl_evaluate.cases` file contains the test cases used for assessment, specifying the inputs and expected outputs required to validate the student's program.

### 3.2.1 | *Modifications to VPL Files*

VPL already supports automatic programming language detection; however, the `vpl_run.sh` file was modified to support multiple programming languages within our proposal, including C, C++, Java, JavaScript, Python, and R. This allows students to use their preferred language when submitting solutions, as described in [16].

In addition, the `vpl_evaluate.sh` script was extended to include filters for Python submissions. This adaptation was necessary because the course used in the experiments, described in the following section, focuses on teaching programming logic. As such, students were not allowed to use built-in functions such as `max()` or `sorted()`. If prohibited code is detected, the system automatically sends a message instructing the student to revise their submission. This script also incorporates the logic for invoking LLMs, as described in Section 3.3. The inclusion of custom preprocessing steps—such as disabling the use of specific Python features (e.g., `sorted`) in the student code—and the addition of `vpl_run.sh` are optional and were intentionally not incorporated into the workflow illustrated in Figure 1.

### 3.2.2 | *Template VPL Activities*

To streamline the use of VPL activities in different teaching contexts, two template activities were created in Moodle and kept hidden from students (the workflow for Identical and Parameterized is shown in Figure 1). These templates serve as baseline configurations, referenced through the “Execution Options” menu under the “Based on” setting. The modifications described in the previous section were applied to both templates.

The first template was designed for Identical Programming Exercises (EP). It was configured to accept only one file per submission and did not include parameterized questions. This simpler setup can be used to reinforce fundamental concepts and provide immediate feedback to students. The second template was created for Parameterized Assessments. In this model, each activity allowed the submission of multiple files, with each file corresponding to a specific parameterized question. The problem statements for these questions must be generated automatically using the open-source **MCTest** environment, ensuring that each student receives a unique version of the assessment.

Support for parameterized questions was fully implemented with the help of **MCTest**, which generates personalized assessments in PDF format for distribution to students. In addition, **MCTest** exports two essential files that must be included in the VPL activity's “Execution Files”: `linker.json`, which contains the test cases for each exam variation, and `students_variations.csv`, which lists each student's email, name, and assigned variation. This entire process was originally presented in [17] and later expanded upon in the book by [7].

The **MCTest** system defines each parameterized question within a single text block composed of two components: a *statement*, which contains the LaTeX text with placeholders (via `[[code:]]`) that are filled at runtime, and a hidden *parameter generator* (via `[[def:]]`), written in Python, which randomizes values and constructs the test suite. These components are rendered side by side in the resulting PDF (Figure 2 illustrates a fully instantiated example). Figure 3 summarizes this structure: the left block presents the student-visible problem with placeholders (e.g., `[[code:limit1]]`), discount rules, examples, and a hidden `[[code:moodle_cases]]` section for VPL test integration; the right `[[def:]]` block generates random thresholds and percentages, produces ten input/output pairs in JSON format for `linker.json`, and extracts the first pair to serve as the example shown in the statement. The processing pipeline ultimately produces personalized PDFs and VPL files that support unique, automated parameterized assessments.

Two templates are available on GitHub for using the modified VPL system, accessible at https://github.com/fzampirolli/mctest. The first template, `V14-EP0_VPL-TEMPLATE.zip`, is located in the `VPL_modification` folder and includes only the three files needed for basic functionality: `vpl_run.sh`, `vpl_evaluate.sh`, and `verificar_arquivo.py`. The second template corresponding to version 14, `V14-AI-feedback.zip`, is also found in the same folder. It is important to remember that before using these templates, the `GROQ_KEY` in `vpl_evaluate.sh` must be defined. It can be obtained from https://console.groq.com/keys.

## 3.3 | LLMs

In order to enable the VPL activity to use AI for evaluating student code, additional lines were added to the end of the script file `vpl_evaluate.sh`. These lines, which follow the prompt presented in the next section, are summarized in this section. Initially, seven LLMs were used to generate automated

1. Write a program that receives the total value of a purchase. Then apply the following rules:

   - If the value $\leq 57 \rightarrow 0\%$ discount
   - If $57 <$ value $\leq 185 \rightarrow 10\%$ discount
   - Otherwise $\rightarrow 20\%$ discount

   Print the final amount (two decimal places).

**Example Input:**

```
113
```

**Example Output:**

```
Amount to be paid (discount=10%) = 101.70
```

**FIGURE 2** | Example of a fully rendered parameterized question from the implementation in Figure 3 (discount thresholds and percentages are randomly generated for each student).

**Part 1 – Statement Block (`[[code:]]`)**

```
Write a program that receives the total value of a purchase. Then apply the following rules:

\begin{itemize}
\item If the value $\leq [[code:limit1]]$ $\to$ 0\% discount
\item If $[[code:limit1]] < $value $\leq [[code:limit2]]$ $\to$ [[code:discount1]]\% discount
\item Otherwise $\to$ [[code:discount2]]\% discount
\end{itemize}

Print the final amount (two decimal places).

\noindent\textbf{Example Input:}
\begin{verbatim}
[[code:case0_inp]]
\end{verbatim}

\noindent\textbf{Example Output:}
\begin{verbatim}
[[code:case0_out]]
\end{verbatim}

% used for test case in linker.json
\begin{comment}
[[code:moodle_cases]]
\end{comment}
```

**Part 2 – Parameter Generator (`[[def:]]`)**

```python
[[def:
import json, random, numpy as np
# --- Random configuration for limits and discount percentages ---
limit1 = random.randint(50, 100) # Upper bound for no discount
limit2 = random.randint(limit1 + 50, limit1 + 150) # Upper bound for first discount tier
discount1 = random.choice([5, 10, 15]) # Medium discount
discount2 = random.choice([20, 25]) # High discount

# --- Generate 10 test cases (input/output pairs) ---
input_list, output_list = [], []
for _ in range(10):
    value = random.randint(10, limit2 + 100) # Random purchase value (student input)
    inp = f"{value}\n"
    # --- Apply discount rules ---
    if value <= limit1:
        final_value = value
    elif value <= limit2:
        final_value = value * (1 - discount1 / 100)
    else:
        final_value = value * (1 - discount2 / 100)
    applied_discount = 100 * (1 - final_value / value)
    out = f"Amount to be paid (discount={applied_discount:.0f}%) = {final_value:.2f}\n"
    input_list.append(inp)
    output_list.append(out)

# --- Package test cases for Moodle/VPL format ---
cases = {'input': np.array(input_list).tolist(), 'output': np.array(output_list).tolist()}
moodle_cases = json.dumps(cases)
# --- Example shown in the problem statement ---
case0_inp = cases['input'][0]
case0_out = cases['output'][0]
]]
```

**FIGURE 3** | Parameterized question implementation.

**TABLE 2** | LLM specifications based on Groq documentation (https://console.groq.com/docs/models), Llama model cards (https://github.com/meta-llama/llama-models/blob/main/models/), and logs from April 2025.

| Model | Params | Context window | Rate limit (RPM) | Provider |
| --- | --- | --- | --- | --- |
| gemma2-9b-it | 9B | 8192 | 30 | Groq |
| llama-3.3-70b-versatile | 70B | 131,072 | 30 | Groq |
| llama-3.1-8b-instant | 8B | 131,072 | 30 | Groq |
| llama3-8b-8192 | 8B | 8192 | 30 | Groq |
| llama3-70b-8192 | 70B | 8192 | 30 | Groq |
| meta-llama/llama-4-maverick-17b-128e-instruct | 17B | 131,072 | 30 | Groq |
| meta-llama/llama-4-scout-17b-16e-instruct | 17B | 131,072 | 30 | Groq |

*Note:* Regarding Llama 4 models, the table considers the context window value from Groq documentation.

feedback, as referenced in line 2 of Algorithm 1 (see https://console.groq.com/dashboard/limits). The list of LLMs and their specifications is shown in Table 2.

The seven models listed in Table 2 were selected empirically based on preliminary tests in our environment. In these tests, they provided the best balance between response quality and throughput, particularly in terms of Requests per Minute (RPM), which is critical for supporting simultaneous evaluations during laboratory sessions. The table summarizes, for each model, its size in billions of parameters (Params), the maximum number of tokens that can be processed in a single request (Context Window), the request rate limit enforced by the provider (RPM), and the service hosting the model (Provider).

These models are accessed through the Groq API to analyze code submitted by students and to provide suggestions for correction or improvement, depending on the results of the automated tests. The model used in each request is randomly selected from the list above. The combined request rate of the models ($7 \times 30 = 210$ RPM) is sufficient to support a class of approximately 30 students, as detailed in the following section. This capacity theoretically allows for seven requests per student per minute, which exceeds the frequency of submissions typically observed during laboratory activities. For reproducibility, all evaluations in this study were executed exclusively with the specific set of models listed in Table 2. The prompt used for each request is shown below, followed by the student's source code (for details on prompt engineering, see [18]). It is important to note that the original prompt was written in Brazilian Portuguese, and all tests were conducted in Brazilian Portuguese; the translation into English was made solely for the purposes of this paper.

> *Analyze the code(s) written by a beginner student. This analysis is used in an automatic output verification system. Do not explain or interpret the code's logic or purpose. There is no problem statement available. Do not suggest code snippets, structures, or functions (such as* `min`, `max`, `sum`, `sort`, `append`, `join`, `map`, *etc.), nor tests or improvements. Ignore* `try/except` *blocks, libraries, dictionaries, and comments. If there are evident errors, indicate the line number and the reason. Use only plain text (not Markdown, HTML, etc.), in Brazilian Portuguese, with a maximum of 500 characters total and no more than 80 characters per line.*

Algorithm 1 describes the steps involved in generating feedback through AI integration. The procedure begins by initializing the configuration and selecting the models. All student submission files are concatenated and, optionally, stripped of comments to streamline the analysis. Then, based on the compilation result and the student's grade, the appropriate AI prompt is selected. For instance, if a compilation error occurs, the *LLM* is asked to interpret it. If the grade is low, suggestions for improvement are requested. For high grades, a general analysis is provided. All interactions are strictly guided by the original prompt to ensure consistency and fairness in evaluation. If the LLM's response includes any code blocks, they are automatically removed to ensure that the feedback remains purely textual and supports student autonomy without offering direct solutions. The resulting feedback is generated and saved in plain text, ensuring compatibility with VPL output formats and integration with the overall evaluation system. The implementation of this algorithm is available in the GitHub repository presented in the previous section, containing all the necessary details for a full understanding of its operation.

**Algorithm 1 AI-Assisted Feedback Generation Script.**

```
1: procedure AI_feedback(submittedFiles)
2:   Initialize AI models list
3:   Set configuration parameters
4:   for each file in submittedFiles do
5:     Concatenate file contents
6:     Remove comments if configured
7:   end for
8:   Determine evaluation approach based on grade
9:   if compilation error then
10:     Query AI for error interpretation
11:   else if grade is low then
12:     Query AI to provide improvement suggestions
13:   else if grade is high then
14:     Query AI to perform code analysis
15:   end if
16:   Process and display AI-powered feedback
17: end procedure
```

Figure 4 illustrates the result of the execution flow defined in Algorithm 1, specifically when the submitted code receives a perfect score. On the left, the VPL interface displays two tabs, `Q1.py` and `Q2.py`, with the second file currently open. Both scripts are concatenated and sent together in a single request to the AI model to optimize API usage. After initializing the model list and preprocessing the student files (lines 1–6 of Algorithm 1), the system selects a prompt aimed at analyzing code quality. A model (e.g., `llama-3.3-70b-versatile`) is randomly chosen and queried. The response shown on the right includes a concise analysis, a timestamp, the model name, and a congratulatory message, ensuring clarity and consistency in the generated feedback.

Figure 5a illustrates a case where a syntax error is detected in the student's code. After preprocessing the code, the system identifies the error and queries a model (e.g., `meta-llama/Llama-2-scout-17b-16e-instruct`) using a prompt specialized for syntax analysis. The response highlights a missing colon in an `if` statement on line 8 of `Q2.py` and suggests the appropriate correction. This demonstrates the system's ability to identify common mistakes and offer targeted, constructive feedback.

Figure 5b shows a scenario where the submitted code is syntactically correct but produces incorrect results. In this case, the system compares the program output with the expected behavior and detects a logic error, such as the misuse of a variable or flawed conditional statements. Based on the assigned score and the type of error identified, a model (e.g.,

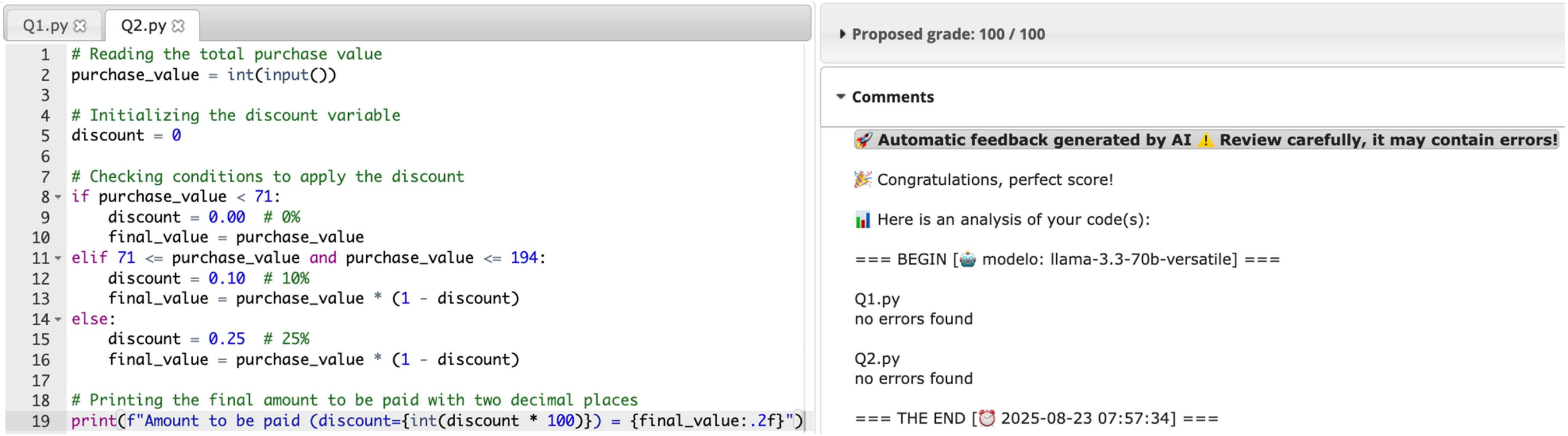

**FIGURE 4** | AI-generated feedback for a fully correct submission.

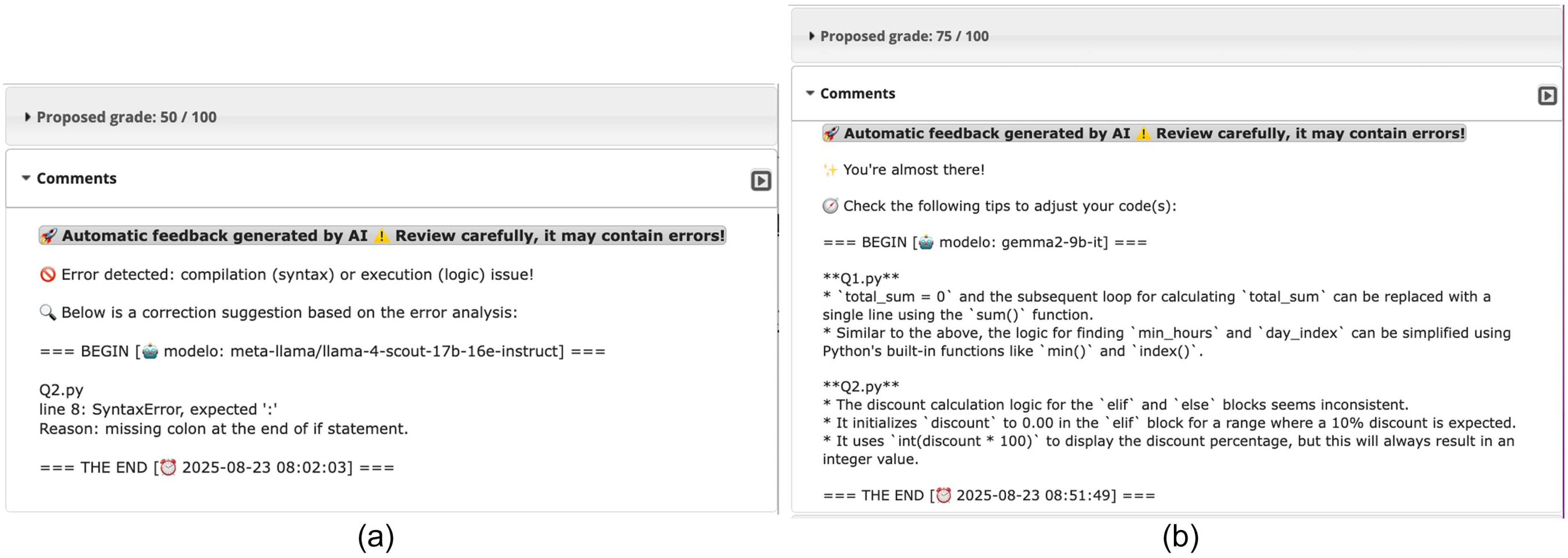

**FIGURE 5** | AI-generated feedback examples. (a) Syntax error in student code (b) Logic error in student code.

`gemma2-9b-it`) is randomly selected to suggest improvements. As illustrated by the feedback for `Q2.py`, the model's analysis is highly specific. It pinpoints a flawed conditional structure by noting the inconsistent discount logic in the `elif` block, where the discount is wrongly set to 0.00. Furthermore, it addresses a more subtle logic error related to data handling, warning that the type conversion `int(discount * 100)` could cause truncation and display an incorrect percentage. This level of detailed analysis guides the user directly to the source of the incorrect output.

It is important to note that, for each evaluation request, one of the seven predefined models is randomly selected to generate fresh feedback. This diversity of responses enables students to compare different perspectives and iteratively refine their code. In this context, students were instructed to request a new evaluation whenever the LLM's feedback was considered unsatisfactory. For example, Figure 4b suggests that Q1.py should use sum(), which is not allowed. The following section presents results obtained from introductory programming courses, highlighting the impact of AI-generated feedback on student learning and performance.

## 4 | Experiments and Discussion

This section presents the educational context, followed by a description of the three participating classes. It also includes results from a final student questionnaire assessing the quality of the feedback. Metrics related to the use of LLMs during the final exam are analyzed to evaluate the proposed method. Finally, potential threats to the method are discussed, including limited student participation and dependency on external APIs.

### 4.1 | Course Context

The introductory Programming Logic course (CS1 [19])[1] is a 12-week course with 4 h of instruction per week. The course covers fundamental concepts in data manipulation (one-dimensional and two-dimensional lists), programming logic (conditionals and loops), and algorithm design for solving technical and scientific problems. It is designed for students enrolled in interdisciplinary bachelor's programs in science and technology, structured as a 3-year degree. During their undergraduate studies, students also take courses in other programs, including Chemistry, Computer Science, and various fields of Engineering.

The ideal time to take this course is during the first academic term of the year, which typically aligns with the student's third quarter in the program. This is also offered during non-ideal terms, often characterized by course repetition, scheduling irregularities, or overlapping commitments. As expected, the average performance of students tends to be higher during ideal academic terms. This confirms that under stable instructional conditions, student performance improves. The method described in the previous section was implemented during the 2025.1 term (February–May), an ideal academic term.

Another aspect that can impact student performance is whether the classes occur during the daytime or in the evening. Students in the daytime classes tend to obtain higher grades than those in the evening classes. This result suggests persistent challenges faced by evening students, possibly due to external factors such as employment, fatigue, or reduced access to academic support. Both daytime and evening classes were considered during the evaluation of our method.

Each year, course coordinators are assigned and can suggest teaching materials and formative Programming Exercises (EPs) through a dedicated Moodle course. These resources are made available to all instructors but are not mandatory. Each instructor has full autonomy to adopt or supplement these materials as needed. Consequently, it is difficult to assess the specific teaching approaches used by each instructor. However, it is possible to identify long-term performance patterns based on historical data.

The literature indicates that failure rates in introductory programming courses averaged around 33% until 2007, but in 2017, around 28% [20]; yet, such rates still cause substantial student frustration and lead to significant institutional and societal costs [21]. In prior offerings of the same course at our institution, the use of parameterized exercises with fully automatic assessment (AA) (but without AI assistance) yielded an average failure rate of 32.5% across 19 classes that adopted AA, compared to 40.9% in 25 classes that relied on traditional manual evaluation [22], with the AA system implemented via the Moodle VPL as detailed in [17]. Furthermore, an earlier large-scale comparison between face-to-face (IP-FF) and blended-learning (IP-BL) offerings—including 10,148 students from 391 IP-FF classes over 9 years and 1632 students from the 10 most recent IP-BL offerings over 5 years, all evaluated using unified exams and manual grading—found a failure rate of 32.3% in the blended modality, slightly lower than the 34.1% observed in face-to-face instruction [23].

## 4.2 | Description of the Three Classes

The experiments involving the method described in Section 3 were conducted in three classes, labeled A, B, and C. Class A was a daytime class taught by one instructor, while classes B and C were evening classes taught by another instructor. On average, each class had approximately 30 students, matching the seating capacity of the university's computer labs. Between February and May 2025, a total of 41 classes of CS1 were offered at our institution. Table 3 summarizes the key demographic, academic, and logistical characteristics of the three classes

**TABLE 3** | Comparison of the three classes involved in the study.

| Category | Class A | Class B | Class C |
| --- | --- | --- | --- |
| Schedule | Morning (Daytime) | Evening | Evening |
| Instructor | Instructor 1 | Instructor 2 | Instructor 2 |
| Enrollment | 44 students | 29 students | 30 students |
| Failure | 14 (31.8%) | 11 (37.9%) | 9 (30.0%) |
| Survey responses | 15 (40.5%) | 18 (62.1%) | 17 (56.7%) |
| Prior knowledge | | | |
| Solid | 6.7% (1/15) | 22.2% (4/18) | 29.4% (5/17) |
| Partial | 66.7% (10/15) | 55.6% (10/18) | 52.9% (9/17) |
| None | 26.6% (4/15) | 22.2% (4/18) | 17.7% (3/17) |
| Employment status | | | |
| Not working | 66.7% (10/15) | 44.4% (8/18) | 41.2% (7/17) |
| Working (part/full-time) | 33.3% (5/15) | 55.6% (10/18) | 58.8% (10/17) |
| Academic background | | CS: 38.9% (7/18) | CS: 47.1% (8/17) |
| | — | IAR Eng.: 27.8% (5/18) | IAR Eng.: 17.6% (3/17) |
| | | Data Sci.: 16.7% (3/18) | Data Sci.: 17.6% (3/17) |
| Ideal term | — | 72.2% (13/18) | 76.5% (13/17) |
| Prog. language | Python | Python (Main), Java, C++ | |
| Formative assessment | — | 84 identical questions via VPL and **AI Feedback** | |
| Summative assessment | **Weekly activities**: | | |
| | (Colab + 12 VPL EPs) | | |
| | **2 exams**: | **3 exams**: | |
| | Two identical questions per exam via VPL + SEB | Two parameterized questions per exam via VPL + SEB | |
| | **AI Feedback** | **AI Feedback** | |

Abbreviations: CS, Computer Science; Data Sci, Data Science; IAR Eng, Instrumentation, Automation, and Robotics Engineering.

involved in the study. After the table, we complement these quantitative indicators with concise descriptions of each group.

#### 4.2.1 | *Class A*

In Class A, a total of 44 students enrolled. Out of these, 37 students completed the course and were evaluated, while 7 students (15.9%) did not complete the course. Among the evaluated students, 7 received an F (Fail). Considering that failure is defined as receiving an F or not completing the course, the total number of students who failed was 14. This results in a final failure rate of 31.8% (14/44). A survey was conducted to assess the students' background knowledge, with a total of 15 responses. Among the respondents, 1 student (6.7%) reported having solid prior knowledge, 10 students (66.7%) reported having partial knowledge, and 4 students (26.6%) reported having no prior knowledge of the course content. In the same survey, 10 students (66.7%) reported not working, 3 students (20.0%) reported working part-time, and 2 students (13.3%) reported working full-time. The course was held in the morning.

The instructor of Class A adopted instructional materials based on Jupyter Notebooks with Python code, and students primarily used Google Colab. Throughout the period, summative assessments were available as Activities (exercises), consisting of 3 Jupyter Notebooks with manual grading, 2 paper-based assessments, and 11 non-parametric questions delivered as VPL activities in Moodle using the AI-generated feedback proposed in this article. Unlike Classes B and C, these 16 activities contributed to the final grade (weight 3 out of 13).

There were two major summative exams, scheduled for weeks 5 (Exam 1) and 11 (Exam 2). The first test focused on conditionals and loops; the second on 1D and 2D lists. All exams consisted of non-parametric questions delivered as VPL activities in Moodle, which also utilized the AI-generated feedback proposed in this study. Students accessed the assessments exclusively through the Safe Exam Browser (SEB; https://safeexambrowser.org).

The final grade was calculated using a weighted harmonic mean. An additional mechanism was available, allowing students to retake specific assessments to improve their grade. Only two students attempted the additional exam, but neither passed. Table 4 presents the performance breakdown for Class A.

#### 4.2.2 | *Classes B and C*

In Class B, a total of 29 students were enrolled. Out of these, 19 students completed the course and were evaluated, while 10 students (34.5%) did not complete the course. Among the evaluated students, 1 received an F (Fail). Considering that failure is defined as receiving an F or not completing the course, the total number of students who failed was 11. This results in a final failure rate of 37.9% (11/29).

In Class C, a total of 30 students were enrolled. Out of these, 24 students completed the course and were evaluated, while 6 students (20.0%) did not complete the course. Among the evaluated students, 3 received an F (Fail). Considering that failure is defined as receiving an F or not completing the course, the total number of students who failed was 9. This results in a final failure rate of 30.0% (9/30).

Table 5 presents the performance of Classes B and C. The observed decline in scores from Exam 1 to 3 reflects the increasing curriculum complexity, progressing from conditionals to 2D lists. The final score was calculated as a weighted arithmetic average based on the weights shown in the table. The student received an F if the $\text{Final score} < 49\%$.

Considering both classes B (29 students) and C (30 students), a total of 59 students were enrolled. A questionnaire was administered during the first week of the term to gather information about the student profile. A total of 35 responses were collected. Of these, 74.3% (26/35) were from students enrolled in their ideal term—that is, those who entered the program in 2024.2 (June–August). The remaining students began their studies between 2020 and 2023. The most common majors were *Computer Science* (42.9%, 15/35), *Instrumentation, Automation, and Robotics Engineering* (22.9%, 8/35), and *Data Science* (17.1%, 6/35). Additionally, students were given the option to choose up to three post-IB (interdisciplinary Bachelor of Science and Technology program) courses.

These classes are composed of students assigned by institutional scheduling systems. The criteria used to allocate students and instructors to each class are not publicly disclosed, resulting in mixed groups with diverse academic backgrounds and progress levels. Another relevant finding is that 57% of the respondents (20/35) reported having a job, which limits the amount of time they can dedicate to their studies.

The instructor of classes B and C adopted instructional materials based on Google Colab notebooks with Python code as the primary programming language [16]. However, some students chose to submit their solutions in Java or C++. Throughout the period, 84 formative assessment questions were made available as VPL activities in Moodle. These exercises did not count toward the final grade and were designed to help students practice programming concepts. After giving students time to attempt the problems independently, solutions were discussed and resolved collaboratively in the lab. All materials remained available on Moodle for students to review and study outside of class.

**TABLE 4** | Performance evolution (mean, standard deviation, median, and number of students) for Class A.

| Assessment | Weight | Mean (SD) % | Median | *N* |
| --- | --- | --- | --- | --- |
| Activities | 3 | 66.80 (31.31) | 76.67 | 45 |
| Exam 1 (Week 5) | 4 | 55.32 (19.50) | 53.00 | 38 |
| Exam 2 (Week 11) | 6 | 62.91 (33.17) | 84.00 | 33 |

*Note:* The grade composition involves activities and two exams with weights summing to 13.

**TABLE 5** | Performance evolution (mean, standard deviation, median, and number of students) across assessments for Classes B and C.

| | | **Class B** | | | **Class C** | | |
|---|---|---|---|---|---|---|---|
| **Assessment** | **Weight** | **Mean (SD) %** | **Median** | ***N*** | **Mean (SD) %** | **Median** | ***N*** |
| Exam 1 (Week 5) | 3 | 61.55 (36.89) | 60.0 | 29 | 75.50 (32.55) | 100.0 | 30 |
| Exam 2 (Week 8) | 3 | 36.17 (34.95) | 20.0 | 23 | 45.77 (33.52) | 40.0 | 26 |
| Exam 3 (Week 11) | 4 | 32.61 (30.56) | 30.0 | 23 | 52.20 (31.19) | 55.0 | 25 |
| Additional Exam (Week 12) | — | 81.50 (22.24) | 95.0 | 10 | 60.83 (40.42) | 67.5 | 6 |

*Note:* Exams 1, 2, and 3 cover increasing levels of complexity. The additional exam is available for students with low grades.

**TABLE 6** | Statistical results using Wilcoxon Signed-Rank test with Holm–Bonferroni correction ($N = 23$).

| **Item** | **Mean (SD)** | **Median** | **S-W *p*** | **W-stat** | **Effect size (*r*)** | ***p*-val** | ***p*-adj** | **Significant** |
|---|---|---|---|---|---|---|---|---|
| Q1 | 3.87 (1.22) | 4 | < 0.001 | 173.5 | 0.55 | **0.004** | **0.021** | **Yes** |
| Q2 | 3.65 (1.27) | 4 | 0.006 | 133.0 | 0.44 | **0.017** | **0.050** | **Yes** |
| Q3 | 3.57 (1.38) | 4 | 0.005 | 141.0 | 0.40 | **0.028** | 0.057 | No |
| Q4 | 3.74 (1.32) | 4 | 0.002 | 137.0 | 0.48 | **0.010** | **0.041** | **Yes** |
| Q5 | 3.48 (1.53) | 4 | 0.001 | 154.0 | 0.29 | 0.084 | 0.084 | No |
| Q6 | 4.43 (0.99) | **5** | < 0.001 | 217.5 | 0.78 | **< 0.001** | **< 0.001** | **Yes** |
| Q7 | 4.30 (0.97) | **5** | < 0.001 | 222.0 | 0.80 | **< 0.001** | **< 0.001** | **Yes** |
| Q8 | **4.57 (0.79)** | **5** | < 0.001 | 249.5 | **0.87** | **< 0.001** | **< 0.001** | **Yes** |

*Note:* Significance based on Holm–Bonferroni adjusted $p$-values ($\alpha = 0.05$). **S-W** $p < 0.05$ indicates non-normality. **Mean (SD)** and **Median** are descriptive. **S-W** $p$ denotes the Shapiro–Wilk normality test $p$-value. **W-stat** is the Wilcoxon test statistic. **Effect size** ($r$) is calculated as $Z/\sqrt{N}$, where $Z$ is the standardized test statistic derived from $W$. Bold values indicate the most favorable results or statistical significance ($p \leq 0.05$).

There were three summative assessments, scheduled for Weeks 5, 8, and 11. The first test focused on conditionals and loops; the second on 1D lists; and the third on 2D lists. Week 12 was reserved for an additional exam. This exam was offered for students with a score $< 59\%$ to improve their final grade. Each test consisted of two parameterized questions created using the **MCTest** system (described in Section 3) and delivered as VPL activities in Moodle. Students accessed the assessments exclusively through the SEB. AI-generated feedback was provided for all submissions.

## 4.3 | Final Questionnaire

After the additional exam, voluntary questionnaires were administered to gather students' perceptions of the adopted teaching approach. The questionnaires were not the same in all classes, but the common questions that are relevant to this research are presented in this section. Responses were collected using a Likert scale ranging from 1 (strongly disagree) to 5 (strongly agree), with 3 indicating a neutral position. Across three classes, a total of 23 students participated in the survey—14 from Class A and 9 from Classes B and C combined.

This section presents only the questions directly related to the method described in Section 3, namely, the evaluation of immediate feedback using AI in programming activities:

**Q1.** *The feedback helped me generate ideas to solve the proposed problems.*

**Q2.** *It reduced my doubts while completing the activities, decreasing the need for instructor support.*

**Q3.** *The feedback was clear and accurate in its explanations.*

**Q4.** *It contributed to the improvement of my grade on the assignment or exam.*

**Q5.** *It stimulated my study habits.*

**Q6.** *I would like this type of feedback to be used in other courses as well.*

**Q7.** *It significantly helped me understand and correct my mistakes.*

**Q8.** *The time between submission and feedback was adequate.*

### *4.3.1 | Descriptive Statistics and Statistical Analysis*

Table 6 presents the descriptive statistics and the results of the inferential analysis for each questionnaire item (Q1–Q8). To verify the statistical significance of the students' perceptions relative to the neutral midpoint of the Likert scale (3), we initially considered a one-sample $t$-test. However, valid application of parametric tests typically requires a sample size large enough ($n \geq 30$) to invoke the Central Limit Theorem regardless of the underlying population distribution [24]. Given our smaller sample size ($N = 23$) and the fact that the Shapiro–Wilk test—shown in column **S-W** $p$—revealed statistically significant deviations from normality for all items (all $p < 0.05$), we adopted the one-tailed non-parametric Wilcoxon Signed-Rank Test. This test evaluates whether students' responses are systematically higher than the neutral value without assuming a normal distribution. The test statistic $W$, reported in column **W-stat**, represents the sum of signed ranks of the differences from the neutral value.

To ensure statistical rigor and control for the Family-Wise Error Rate (FWER) arising from multiple comparisons, we applied the Holm–Bonferroni sequential correction [25], with adjusted results displayed in column ***p*-adj**. The uncorrected $p$-values are retained in column ***p*-val** for transparency regarding the initial statistical signal. Additionally, as Cohen's $d$ relies on means and standard deviations, which are less robust for non-normal data, we calculated the rank-biserial correlation ($r$) to assess the magnitude of the effect size for the non-parametric test, shown in column Effect Size ($r$). We interpreted the magnitude of the effect using the thresholds proposed by [26] for correlation coefficients: values of 0.1, 0.3, and 0.5 represent small, medium, and large effects, respectively.

As shown in Table 6, the analysis yielded positive results, particularly for items Q6 (future use), Q7 (understanding and error correction), and Q8 (timeliness). Looking at columns **Median** and **Effect Size (r)**, these items demonstrated strong significance ($p_{adj} < 0.01$) with median scores of 5 and large effect sizes ($r > 0.7$), confirming high student satisfaction with the tool's utility and speed. Furthermore, items Q1 (idea generation), Q2 (reduced doubts), and Q4 (grade improvement) were also confirmed as statistically significant after the Holm–Bonferroni adjustment (see column ***p*-adj** $\leq 0.05$ – with Q2 at 0.04974), showing medium-to-large effect sizes. This reinforces that the AI feedback effectively scaffolded the learning process. Conversely, items Q3 (clarity) and Q5 (study habits) did not reach the adjusted significance threshold in column **Significant**. However, it is worth noting that Q3 showed a significant raw signal in column ***p*-val** ($p = 0.028$), suggesting a positive trend that was constrained by the conservative nature of the FWER correction, given the sample size. In contrast, Q5 showed higher variability and no initial significance.

The internal consistency of the questionnaire, measured using Cronbach's alpha, was $\alpha = 0.92$, indicating a high degree of reliability regarding students' general satisfaction. As suggested by [27], this value is well above the acceptable threshold of 0.70, indicating a high degree of internal consistency for this sample. While the sample size precludes a comprehensive dimensionality analysis, the high alpha value suggests strong reliability regarding the students' reported satisfaction.

### 4.3.2 | Response Distribution

Figure 6 illustrates the distribution of student responses to all AI-related feedback items in the questionnaire using box plots [28]. To enhance interpretation, the graph also highlights key statistical indicators: red circles represent the mean for each item, while blue triangles, black squares, and inverted green triangles indicate the first quartile (25th percentile), the median (50th percentile), and the third quartile (75th percentile), respectively. A dashed horizontal line indicates the neutral midpoint of the Likert scale (value 3).

Visually, items Q1 through Q5 have a median value of 4 (black squares), indicating generally positive perceptions of the feedback system. Items Q6, Q7, and Q8 stand out because both their median and third quartile reached the maximum value of 5, reflecting strong agreement with statements about the feedback's timeliness (Q8), its contribution to understanding and error correction (Q7), and the desire to adopt it in other courses (Q6).

Items Q3 and Q5 exhibit the greatest variability, with wider interquartile ranges and outliers, suggesting more diverse student experiences regarding the clarity of explanations (Q3) and the impact of feedback on study habits (Q5). Overall, the graphical indicators align with the statistical results presented in Table 6, reinforcing that the feedback system was well received by students across multiple dimensions.

## 4.4 | Use of LLMs During Exam 3

Figure 7 presents the HTTP status code metrics recorded during Exam 3 for classes B and C, obtained from the monitoring page at https://console.groq.com/dashboard/metrics. In Class B, 25 students took the exam between 7:00 p.m. and 9:00 p.m., while in Class C, 23 students completed it between 9:00 p.m. and 11:00 p.m.

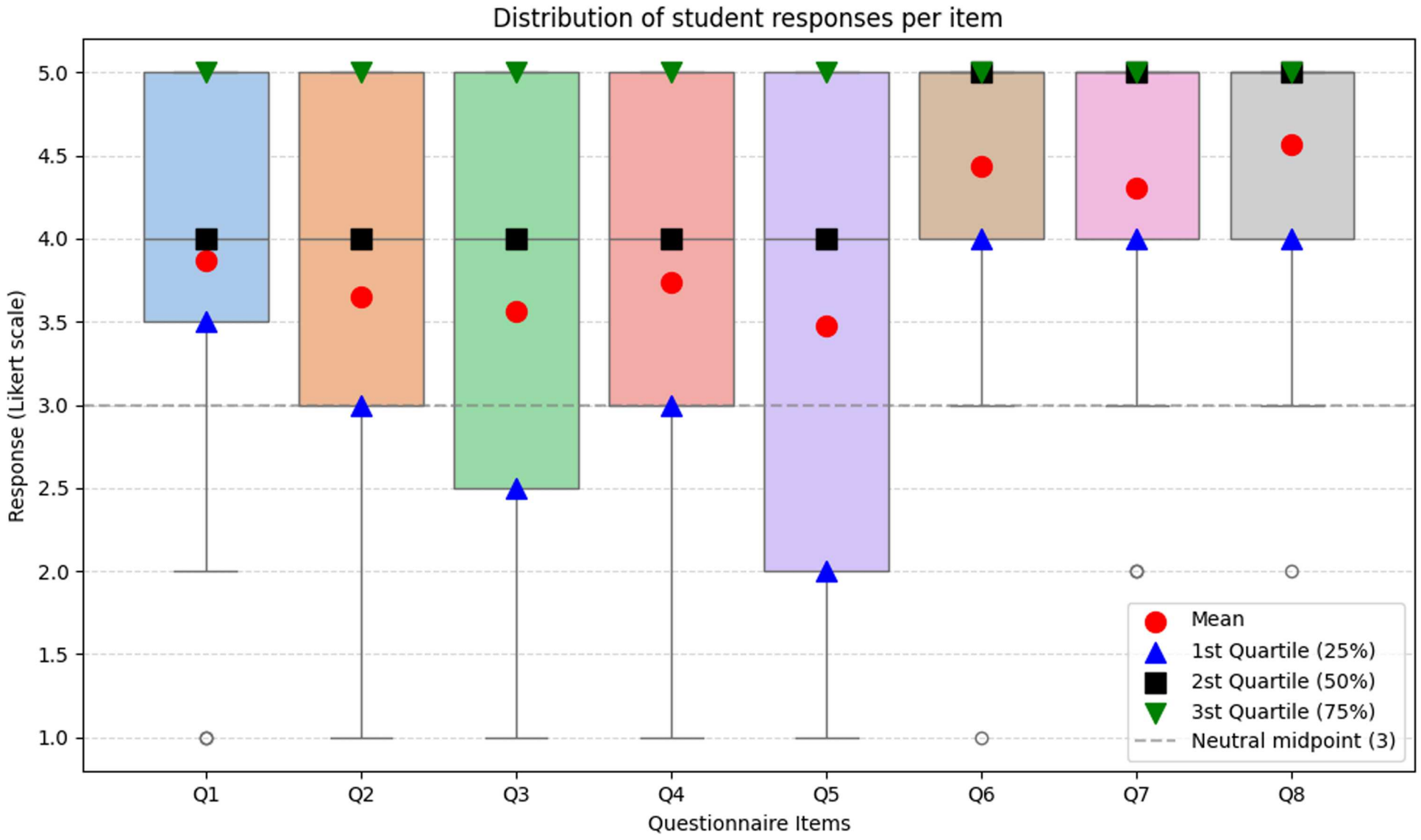

**FIGURE 6** | Distribution of responses to the questionnaire items related to AI-generated feedback.

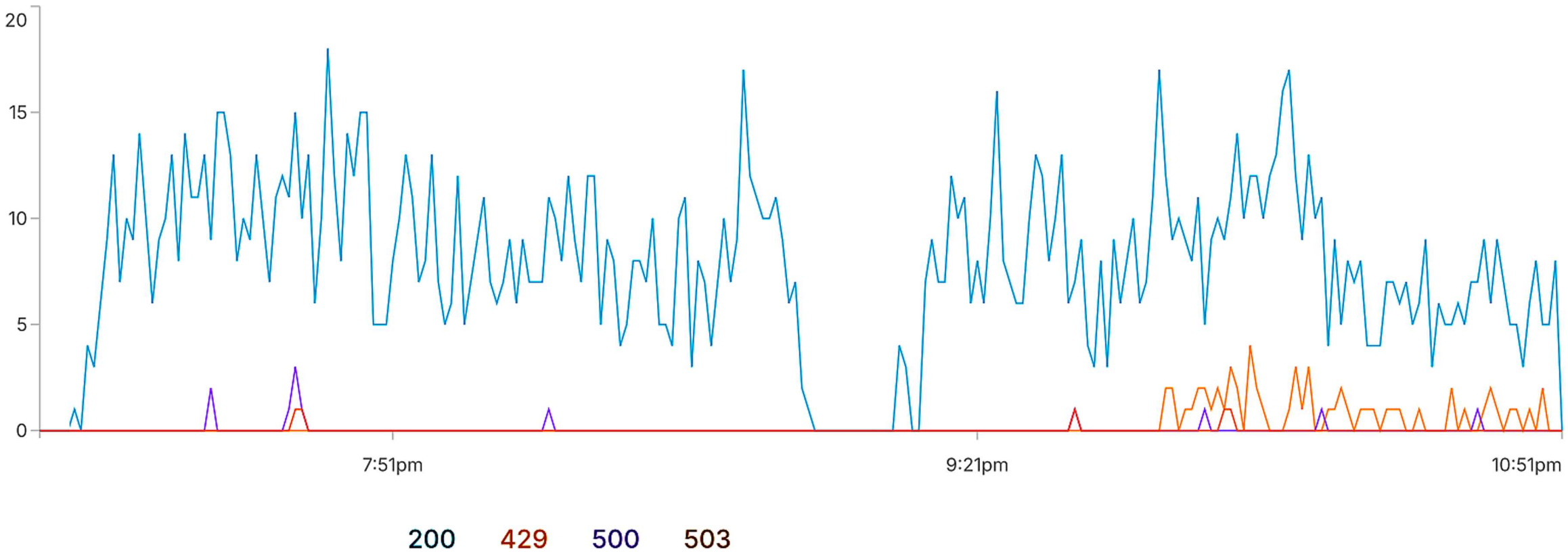

**FIGURE 7** | HTTP status code metrics recorded during Exam 3 for classes B and C. The colors represent different API response states: **200 (Blue)** indicates a successful request; **429 (Orange)** indicates “Too Many Requests” (rate limit exceeded); **500 (Purple)** and **503 (Brown)** indicate internal server errors or service unavailability. The low frequency of non-200 codes confirms the system's stability.

The figure reveals a predominance of HTTP 200 status codes (in blue), indicating successful responses from the Groq API. Importantly, no request exceeded the established rate limits during peak usage, as evidenced by the relatively low and sporadic occurrence of HTTP 429 (Too Many Requests, in orange), HTTP 500 (Internal Server Error, in purple), and HTTP 503 (Service Unavailable, in brown). These error codes appeared only occasionally and did not prevent students from completing their exams.

This pattern confirms the viability of the proposed architecture to support multiple simultaneous users during a class period. Nonetheless, as mentioned in the previous section, internally hosting the LLM could further enhance system stability and scalability, particularly in scenarios involving larger classes or overlapping class sessions.

In April 2025, when this experiment was conducted during Exam 3, the API usage dashboard at https://console.groq.com/dashboard/usagedisplayed the following message, indicating that no cost would be incurred unless an upgrade was performed:

```
Monthly Spend
$1.86 USD
Projected cost calculation as if you
were enrolled in billing. You will not
be billed until you upgrade.
```

## 4.5 | Threats to the Method

Some threats to the method presented in this paper can be identified. One limitation is the response rate to the final questionnaire (approximately 24%, 23/96 students). This participation level can be attributed to the timing of the survey, which was administered voluntarily after Week 11. At this stage of the academic term, students typically face a significant workload due to final exams or have already completed their academic requirements. Regarding potential response bias, the anonymity of the data collection prevents a direct comparison of academic performance (grades or failure rates) between respondents and non-respondents. However, the respondents included students from both daytime and evening classes, providing a cross-section of the varying demographics present in the course. While higher response rates are always desirable, optional end-of-course surveys frequently suffer from lower engagement due to student fatigue.

Another challenge lies in the inherent difficulty of quantitatively determining whether students effectively engaged with the feedback to improve their subsequent submissions. Additionally, reliance on the Groq API—used to access the models discussed in Section 3.3—introduces a potential vulnerability, as the API is subject to changes. It is important to emphasize that, despite the promising results and the statistical significance observed, the findings reported so far should not be considered conclusive. Further research, ideally involving control groups, is necessary to establish stronger evidence of the effectiveness and reliability of the proposed method.

A potential mitigation strategy for concerns regarding scalability and API stability is for the educational institution to host LLMs on its internal network. This approach would allow the method to be deployed across multiple classes simultaneously, potentially circumventing the request constraints described in this paper.

# 5 | Conclusions

This study introduced a method to enhance programming education by integrating AI-generated feedback into parameterized coding exercises using the Moodle VPL plugin. The proposed method leveraged multiple LLMs to deliver immediate and personalized feedback, aiming to support student autonomy while maintaining academic integrity and promoting scalability without increasing instructors' workload. As discussed in Section 2, many proposals in previous work are external applications without a direct integration to an LMS (e.g., Moodle) and frequently do not release source code. Our proposal, on the other hand, is open source and also integrated with the Moodle VPL plugin. It can potentially increase the impact of the system described in this paper.

Empirical evidence collected from three undergraduate classes indicates positive student perceptions, with statistically significant results across key pedagogical aspects such as idea generation, feedback clarity, autonomy, and timeliness. While responses regarding the influence on study habits were more varied, the overall internal consistency of the questionnaire (Cronbach's $\alpha = 0.92$) reinforces the robustness of the findings. The study also highlights challenges specific to evening students, such as fatigue and limited academic support, suggesting that instructional context plays a critical role in the effectiveness of feedback strategies.

By automating the detection of syntax and logic errors, the system frees instructors to focus on higher-level interventions and complex conceptual misunderstandings rather than debugging individual lines of code. The statistically significant positive perception regarding AI-based feedback suggests that students can engage in an iterative cycle of submission and refinement without constant instructor intervention. Furthermore, the method showed particular promise for addressing educational inequities. Given the challenges faced by evening students, such as fatigue and limited access to academic support, the higher availability of intelligent feedback can become a key tool to improve learning.

Our proposal potential extends beyond introductory programming courses. Topics that require iterative problem-solving and immediate feedback can be useful in other courses, such as data science, algorithm design, and more advanced programming courses. The impact on these other contexts could be further investigated in future research.

In future work, deploying the system locally within institutional networks can be investigated. Deploying open models within the local network of the institution will not only eliminate data privacy concerns and API costs but can also reduce feedback latency to near-real-time levels. Previous work has shown that open LLMs can be a suitable choice for automated feedback of programming exercises [14]. In summary, this approach can improve performance, reduce external dependencies, and strengthen evidence of effectiveness at scale.

Complementing the analysis presented in this paper, future work could also explore micro-longitudinal patterns within individual coding sessions. By analyzing the sequence of submissions and feedback utilization during a single activity, researchers can distinguish between productive struggle and passive trial-and-error. This granular data could inform the development of adaptive systems that dynamically tailor feedback intensity. Furthermore, systematic comparisons across different LLMs are needed to assess their pedagogical value. While this study employed seven models to ensure availability, future investigations should benchmark whether specific architectures or training regimes produce more effective tools for novice programmers, considering both the technical accuracy and the clarity and tone of the explanations.

The use of fine-tuned models or RAG (Retrieval-Augmented Generation) approaches [29, 30] could be studied in the context of introductory programming exercises. This could potentially reduce hallucinations by considering verified pedagogical examples in the AI-based feedback. Future research could also broaden the experimental sample and conduct systematic comparisons across different LLMs to assess their pedagogical value.

---

## Acknowledgments

The authors gratefully acknowledge the support and resources provided by the institution for conducting this research. This study was financed in part by the Coordenação de Aperfeiçoamento de Pessoal de Nível Superior - Brasil (CAPES) – Finance Code 001. The Article Processing Charge for the publication of this research was funded by the Coordenação de Aperfeiçoamento de Pessoal de Nível Superior - Brasil (CAPES) (ROR identifier: 00x0ma614).

## Funding

The authors received no specific funding for this work.

## Disclosure

The authors have nothing to report.

## Conflicts of Interest

The authors declare no conflicts of interest.

## Data Availability Statement

The data that support the findings of this study are available at https://github.com/fzampirolli/mctest and at https://colab.research.google.com/drive/1CRc761UtgFNN3c3D10Qa2TgTAKbWPBWC.

## Endnotes

[1] The course is named *Information Processing* in the institution where the method was applied.